\documentclass[11pt]{article}

\usepackage[margin=1in]{geometry}
\usepackage[T1]{fontenc}
\usepackage{lmodern}
\usepackage{amsmath}
\usepackage{amssymb}
\usepackage{graphicx}
\usepackage{xcolor}
\usepackage{natbib}
\usepackage{authblk}

\usepackage{longtable}
\usepackage{booktabs}
\usepackage{url}
\usepackage{fancyvrb}
\usepackage{tcolorbox}
\tcbuselibrary{skins, breakable}

\newtcolorbox{promptbox}[1]{
  enhanced,
  colback=blue!4!white,
  colframe=blue!55!black,
  coltitle=white,
  fonttitle=\bfseries\small,
  title={#1},
  breakable,
  boxsep=3pt,
  left=4pt, right=4pt, top=2pt, bottom=2pt
}

\newtcolorbox{responsebox}[1]{
  enhanced,
  colback=gray!8!white,
  colframe=gray!55!black,
  coltitle=white,
  fonttitle=\bfseries\small,
  title={#1},
  breakable,
  boxsep=3pt,
  left=4pt, right=4pt, top=2pt, bottom=2pt
}

\usepackage[colorlinks=true,linkcolor=blue!60!black,citecolor=blue!60!black,urlcolor=blue!60!black]{hyperref}

\title{Specializing Language Models for Cyber Threat Intelligence Synthesis via AI-Driven Preference Optimization}

\author[1]{Bai Chien Kao}
\author[1]{Amin Hass}
\author[1]{Benjamin Glen McCarty}
\affil[1]{Accenture Cybersecurity Lab}
\affil[ ]{\small\texttt{\{bai.chien.kao, amin.hassanzadeh, benjamin.g.mccarty\}@accenture.com}}
\date{}

\begin{document}

\maketitle

\begin{abstract}
This paper introduces a novel CTI-Agent designed for private and expert-aligned intelligence synthesis. We propose a multi-scale Direct Preference Optimization (DPO) framework that integrates privacy-preserving techniques with AI-driven preference learning to enhance the synthesis of specialized intelligence data. Our approach addresses the challenges of maintaining data confidentiality while ensuring that the generated outputs align closely with domain expertise. We evaluated a three-stage pipeline (DAPT, SFT, DPO) across 8B (Llama3), 20B (GPT-OSS), and 70B (Primus) scales, with full DAPT+SFT+DPO applied to the 8B and 20B models, while Primus-70B served as an SFT-only high-parameter baseline, to construct an expert-aligned intelligence synthesis model. Experiments employed GPT-5.1 as the AI Judge to evaluate output quality across multiple dimensions. Results demonstrate that a DPO-aligned mid-sized private model (20B) can approach the performance of frontier models such as GPT-5.4, achieving expert-level CTI synthesis while maintaining full data sovereignty.
\end{abstract}


\section{Introduction}
In the rapidly evolving landscape of cybersecurity, Cyber Threat Intelligence (CTI) analysts are inundated with an overwhelming volume of daily threat reports, leading to critical challenges in efficient incident triage and summarization \citep{balasubramanian2025generativeai, shah2024aidrivencti}. To ground our approach in a publicly accessible and operationally urgent use case, we focus on the daily CTI news synthesis task---leveraging Cyber Intel Daily Brief reports to deliver real-time, actionable intelligence to security teams.

General-purpose language models face two primary limitations: (1) \textbf{Data privacy risks}, as analysis for private organizational environments requires respecting internal constraints; and (2) \textbf{Safety-alignment refusals}, where commercial models decline to process malware samples, exploit code, or sensitive vulnerability details. CTI analysis can be blocked either by the model itself or by the guardrail layer of a public API service. During our experiments, Azure OpenAI's content management policy blocked a routine analysis call on a ransomware news article (American Radio Relay League ransom payment \citep{arrl2024security}), despite the article being a standard industry report. The raw API response was:

\begin{responsebox}{HTTP 400 --- Content Filter Response}
\begin{Verbatim}[fontsize=\small]
HTTP 400 Bad Request
{
  "error": {
    "message": "The response was filtered due to the prompt
      triggering Azure OpenAI's content management policy.",
    "code": "content_filter",
    "status": 400,
    "innererror": {
      "code": "ResponsibleAIPolicyViolation",
      "content_filter_result": {
        "hate":      { "filtered": false, "severity": "safe" },
        "self_harm": { "filtered": false, "severity": "safe" },
        "sexual":    { "filtered": false, "severity": "safe" },
        "violence":  { "filtered": true,  "severity": "high" }
      }
    }
  }
}
\end{Verbatim}
\end{responsebox}

This illustrates how commercial API guardrails can silently block legitimate security analysis workflows, making them unsuitable for operational CTI environments where such content is routine. We introduce a Private CTI-Agent framework combining DAPT, SFT, and DPO across 8B, 20B, and 70B models to address both limitations. We refer to this systematic blocking of legitimate CTI content by commercial safety guardrails as \textit{over-rejection}.

Prior work on NLP for cybersecurity has progressed from rule-based IoC extraction \citep{liao2016acing} and threat knowledge graph construction \citep{gao2024threatkg} to domain-specialized models such as SecureBERT \citep{aghaei2022securebert} and instruction-tuned LLMs evaluated on MITRE frameworks \citep{iyer2026cyberllm}. Recent surveys confirm the rapidly expanding role of LLMs across cybersecurity tasks \citep{xu2025llmsecurity, ferrag2025generativeai}, with NLP-based techniques showing particular promise for CTI extraction and analysis \citep{arazzi2025nlpcti, srinivas2025soc, kshetri2025agenticai}. However, existing work largely targets discriminative tasks or broad automation pipelines and does not address the generation of structured, expert-aligned intelligence products---the gap our framework fills.

Our contributions are:
\begin{itemize}
    \item A set of domain-specialized language models trained via a three-stage pipeline (DAPT, SFT, DPO)---Llama3-8B \citep{dubey2024llama3} and GPT-OSS-20B \citep{openai2025gptoss} with full DPO alignment, and Primus-70B \citep{trendcybertron2025primus} as an SFT-only high-parameter baseline---serving as the core inference component of a privacy-preserving CTI synthesis agent.
    \item An alignment pipeline mitigating over-rejection via automated AI-driven feedback.
    \item Comparative evaluation against GPT-5.4 showing that our 20B DPO-aligned model approaches frontier performance.
    \item A demonstration that frontier-competitive CTI synthesis quality is achievable under commodity hardware constraints, requiring no large-scale distributed infrastructure.
\end{itemize}

We implement and evaluate our framework using LLMs of varying scales, measuring AI Judge predictions to assess summary accuracy and consistency. The results show that DPO-aligned private models can approach the quality of frontier models such as GPT-5.4, with our 20B specialist achieving 98.0\% HPR---demonstrating that a mid-sized private model (20B) is a viable alternative to large commercial APIs without compromising data privacy.
The remainder of this paper is structured as follows. Section 2 describes the methodology. Section 3 presents the system architecture. Section 4 reports experimental results. Section 5 concludes.

\section{Methodology}
The objective of this research is to evaluate the feasibility of developing high-performance, private Cyber Threat Intelligence (CTI) agents using multi-scale language models. To achieve expert-level intelligence while ensuring data sovereignty, we use a three-stage training framework: Domain-Adaptive Pre-training (DAPT), Supervised Fine-Tuning (SFT), and Direct Preference Optimization (DPO). This methodology focuses on bridging the performance gap between small-to-mid-scale private models and commercial baselines through rigorous domain adaptation and multi-dimensional alignment. The pipeline is motivated by \citet{gururangan2020dapt}, who demonstrated that DAPT consistently improves downstream task performance across diverse domains. To manage the VRAM overhead of adapting billion-parameter models, we employ Low-Rank Adaptation (LoRA) \citep{hu2022lora} throughout all fine-tuning stages, which reduces trainable parameters by several orders of magnitude without sacrificing adaptation quality.

\subsection{Dataset Construction and Preparation}
We categorized our datasets into three types based on the training stage: Domain-Adaptive Pre-training (DAPT), Supervised Fine-Tuning (SFT), and Direct Preference Optimization (DPO).

\subsubsection{DAPT Dataset (Domain Knowledge)}
The DAPT dataset focuses on teaching the model cybersecurity language and technical concepts. We collected 1.1 GB of raw technical text from the sources listed in Table~\ref{tab:dapt_sources}.

\begin{table}[htbp]
\centering
\caption{DAPT corpus sources (total 1.1 GB).}
\label{tab:dapt_sources}
\begin{tabular}{@{}lrp{7.0cm}@{}}
\toprule
Source & Size & Description \\
\midrule
{Organization} CTI Emails & 4 MB & Internal threat-alert communication logs. \\
{Organization} SOC OpenCTI Reports & 960 MB & Structured incident reports and threat data. \\
APT Report Repository & 43 MB & Public PDF reports on APT campaigns \citep{blackorbird2024aptreport}. \\                                   
CVE Data & 103 MB & Vulnerability descriptions and specifications \citep{cveproject2024cvelist}. \\
\bottomrule
\end{tabular}
\end{table}

\subsubsection{SFT and Test Datasets (Task Alignment)}
To train the model on the task of professional CTI synthesis, we used a dataset consisting of Raw CTI News Text paired with human-written Organization Cyber Intel Daily Briefs. The 2,970 records were split as shown in Table~\ref{tab:dataset_split}.

\begin{table}[htbp]
\centering
\caption{SFT and test dataset split (2,970 total records).}
\label{tab:dataset_split}
\begin{tabular}{lccp{9cm}}
\toprule
Split & Proportion & Records & Purpose \\
\midrule
SFT & 66\% & 1,960 & Task-format training (three-field CTI output). \\
Test & 34\% & 1,010 & Evaluation; ground truth for DPO pair generation. \\
\bottomrule
\end{tabular}
\end{table}

\subsubsection{DPO Dataset (Expert Preference)}

The DPO dataset is utilized to refine the quality of the model by comparing ``Chosen'' and ``Rejected'' responses. Outputs were labeled using a dual-criteria mechanism: (1) \textbf{AI Judge (GPT-5.1)}, which scored each output against the human-written reference on accuracy, factual correctness, coverage, clarity, and relevance (Section~\ref{sec:judge_prompt}); and (2) \textbf{Context-Judge}, which applied semantic similarity against the ground-truth Organization Daily Briefs and pure JSON format validation. Outputs with high semantic similarity to the Test Set ground truth were labeled ``Chosen,'' while those with low scores, technical discrepancies, or failing \texttt{is\_pure\_json} / containing \texttt{dirty\_tags} were automatically labeled ``Rejected.''

\subsubsection{Data Cleaning and Technical Segmentation}
To improve the quality of the 1.1 GB DAPT corpus, we implemented the four-step cleaning and segmentation pipeline shown in Table~\ref{tab:data_cleaning}. This ensures the model focuses on technical semantic patterns rather than administrative noise.

\begin{table}[htbp]
\centering
\caption{DAPT corpus cleaning and segmentation pipeline.}
\label{tab:data_cleaning}
\begin{tabular}{lp{3.5cm}p{9.5cm}}
\toprule
Step & Name & Key Detail \\
\midrule
1 & Noise Reduction & Regex engine strips emails, phone numbers, page headers/footers, and citation brackets. \\
2 & Context-Aware Seg.& Segment-and-truncate logic preserves semantic continuity across long dense reports. \\
3 & Token Control & Text encoded with base model tokenizer; split into 1,024-token segments (max context: 8,192). \\
4 & Formatting & Exported as JSONL; each entry is one high-entropy technical segment. \\
\bottomrule
\end{tabular}
\end{table}

\subsubsection{Target Intelligence Schema}

The \textbf{Organization Cyber Intel Daily Brief} is a curated threat intelligence publication distributed daily to security decision makers and SOC teams. Each edition opens with an \textit{Executive Summary} covering the most critical incidents in the past 24 hours, followed by individual threat entries drawn from public news, vendor advisories, and partner feeds. Each entry is structured around four fields: (1) \textbf{Title} --- a concise headline identifying the threat or incident; (2) \textbf{Why it matters} (WIM) --- a strategic assessment of business and operational impact; (3) \textbf{Summary} --- a technical narrative including CVE identifiers, CVSS scores, affected versions, and exploitation status; and (4) \textbf{Analyst Insight} (ANI) --- expert commentary on organizational risk, recommended mitigations, and third-party intelligence assessments. This structured format makes the Cyber Intel Daily Brief both human-readable for analysts and machine-parseable for downstream automation. In our pipeline, the Title is taken directly from the source article and is not generated by the model. The model generates the three analytic fields (WIM, Summary, and ANI), which are the fields scored by the AI Judge and validated in the Pure JSON Rate check.

We used the Organization's Cyber Intel Daily Brief as our gold-standard template. A standard output must provide a multi-layered technical analysis rather than a simple news summary. The following example, drawn from a real Cyber Intel Daily Brief entry, illustrates the requirement for technical density (CVE IDs, patch versions) and strategic context (vendor/partner assessments) that the DPO loop specifically incentivizes.

\begin{responsebox}{Example: Cyber Intel Daily Brief Entry}
\begin{Verbatim}[fontsize=\small]
Title: Palo Alto Networks patches firewall zero-day
       exploited for DoS attacks.

Why it matters: This vulnerability has the potential to
  disrupt critical firewall functions, which can be exploited
  for denial-of-service attacks impacting network availability.

Summary: Palo Alto Networks addressed CVE-2024-3393
  (CVSS v3 7.5) in the DNS Security feature of PAN-OS.
  Patches include versions 10.1.14-h8, 10.2.10-h12,
  11.1.5, and 11.2.3. PAN-OS 11.0 (end-of-life) will
  not receive a fix.

Analyst Insight: Despite a "moderate urgency" rating,
  real-world exploitation shows low-severity issues can
  escalate quickly. Partner threat intelligence rates this
  medium risk due to the potential for persistent DoS on
  externally exposed devices.
\end{Verbatim}
\end{responsebox}

\subsection{Model Training and Evolution}
We established a tiered matrix of three candidate models (8B, 20B, and 70B) to test the scalability of expert alignment. Each model is trained through a sequential three-stage pipeline designed to convert general linguistic capabilities into specialized CTI expertise. Model selection was guided by complementary considerations of scale, architecture, and pre-training provenance. \textbf{Primus-70B} \citep{trendcybertron2025primus} was selected as the high-parameter baseline because it has already undergone cybersecurity-focused pre-training on a curated open-source dataset \citep{yu2025primus}, making it domain-aware from the outset. As Primus-70B is built on the Llama architecture, \textbf{Llama3-8B} \citep{dubey2024llama3} was included as a compact counterpart from the same model family, probing whether a significantly smaller parameter count can still acquire CTI task proficiency. \textbf{GPT-OSS-20B} \citep{openai2025gptoss} serves as a mid-scale architectural contrast: originating from a different training lineage, it also exposes intermediate reasoning through a dedicated thinking channel, offering an additional signal for preference pair construction.

In the \textbf{DAPT} stage, we perform continued pre-training on the 1.1 GB CTI corpus using LoRA via the Unsloth library on a single A100 GPU, embedding deep cybersecurity concepts and terminology directly into the model weights. As Primus-70B enters the pipeline with existing cybersecurity domain knowledge, it bypasses DAPT and proceeds directly to SFT. In the \textbf{SFT} stage, models are fine-tuned on labeled input--output pairs to establish task-format proficiency, forcing adherence to the professional three-field output structure: \textit{Why it matters}, \textit{Summary}, and \textit{Analyst Insight} (the Title is taken directly from the source article). Finally, the \textbf{DPO} stage applies contrastive optimization over Chosen and Rejected response pairs, aligning the model with expert preferences without requiring a separate reward model. This multi-stage approach aligns with \citet{kumar2026sml}, who demonstrate that guided data generation is an effective strategy for building domain-specific small language models. The training process encountered significant hardware constraints across all three scales; these infrastructure decisions and resource trade-offs are detailed in Section~\ref{sec:hardware}.

\subsection{Multi-Dimensional Alignment}
Building on RLHF \citep{ouyang2022training}, which aligns language models via a learned reward model and policy gradient optimization, we adopt Direct Preference Optimization (DPO) \citep{rafailov2023dpo}---a reward-model-free reformulation that treats alignment as supervised classification over preference pairs. However, preference optimization is not without risk: contrastive gradient updates can degrade pre-trained capabilities, a phenomenon known as the \textit{alignment tax} \citep{lin2023alignmenttax}. This degradation may be particularly acute in smaller architectures, where limited parametric capacity constrains the model's ability to simultaneously maintain structural fidelity and absorb preference optimization signals. We extend DPO to the CTI domain, where the preference signal combines automated structural validation, semantic similarity scoring \citep{reimers2019sbert}, and AI-judge quality ratings. The alignment engine generates DPO preference pairs by evaluating candidate outputs through two automated feedback mechanisms:

\subsubsection{LLM-as-a-Judge}
To scale the labeling process, GPT-5.1 acts as an automated judge, scoring each analytic field of an output against the human-written reference on accuracy, factual correctness, coverage, clarity, and relevance; the full prompt is given in Section~\ref{sec:judge_prompt}.

We apply two objective metrics to identify Rejected samples.

\paragraph{Pure JSON Rate (PJR)}
Measures the fraction of outputs that strictly adhere to the JSON schema without Markdown artifacts or conversational fillers, reflecting the model's instruction-following reliability. Here, \texttt{is\_valid\_json} encompasses syntactic validity, required field presence, and schema key correctness.
\begin{equation}
  PJR = \frac{\sum_{i=1}^{N} \bigl[\texttt{is\_valid\_json}(O_i) \wedge \neg\texttt{has\_markdown}(O_i)\bigr]}{N}
\end{equation}
where $O_i$ is the model output and $N$ is the total number of samples.

\paragraph{Semantic Similarity Average (SSA)}
Calculated using embedding-based cosine similarity \citep{reimers2019sbert} against the human gold-standard brief, measuring how well the model captures the core technical content.
\begin{equation}
  SSA = \frac{1}{N} \sum_{i=1}^{N} \left( \frac{\mathbf{v}_{O_i} \cdot \mathbf{v}_{R_i}}{\|\mathbf{v}_{O_i}\|\,\|\mathbf{v}_{R_i}\|} \right)
\end{equation}
where $\mathbf{v}_{O_i}$ and $\mathbf{v}_{R_i}$ are the embedding vectors of the model output and human reference, respectively. Any output failing the PJR check (dirty tags or format violations) is automatically assigned as a Rejected sample regardless of its SSA score.

\section{System Architecture}
The Private CTI-Agent architecture uses a three-stage pipeline to transform raw security data into intelligence products that match expert expectations while keeping all data private.
First, in the Data Orchestration and Preprocessing stage, the system analyzes raw CTI feeds (this research uses the public cybersecurity news site The Hacker News as a primary source) to find key information. Based on these keys, the system searches for related technical documents and identifies entities like CVE IDs and MITRE ATT\&CK TTP tags. To keep the technical context accurate, the cleaned data is split into segments and stored in a Retrieval-Augmented Generation (RAG) vector store.
Second, the processed data enters the Multi-Scale Model Matrix. Here, a domain-adapted GPT-OSS-20B model acts as a ``Technical Expert.'' It retrieves specific evidence from the RAG store and sends the enriched data to different analysis models, such as SFT Llama3-8B, GPT-OSS-20B, or Primus-70B. Each model performs a Three-Dimensional Analysis: ``Why it matters,'' ``Summary,'' and ``Analyst Insight.''
Finally, the system uses a Direct Preference Optimization (DPO) loop to improve performance. This cycle refines the model by reducing the gap between AI Judge scores and the gold-standard reference outputs. This ensures the output meets professional cybersecurity standards.

\subsection{Autonomous CTI Analysis Pipeline}
\begin{figure}[ht]
    \centering
    \includegraphics[width=0.85\linewidth]{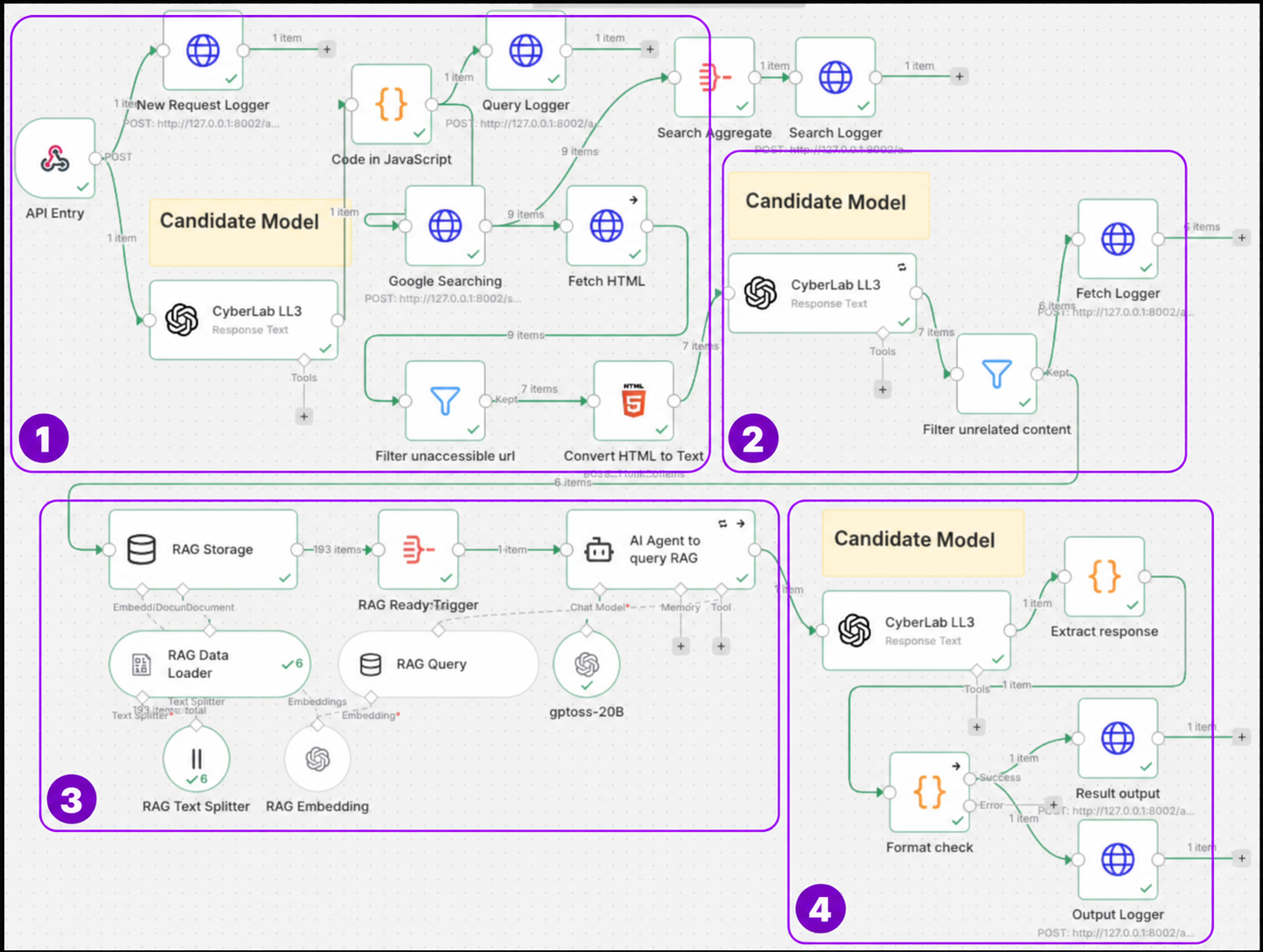}
    \caption{CTI Analysis workflow}
    \label{fig:cti_workflow}
\end{figure}

The core operational logic is built upon a four-stage agentic pipeline, as illustrated in Figure~\ref{fig:cti_workflow}. This modular approach ensures that raw technical data is transformed into high-fidelity intelligence through successive layers of refinement.

\subsubsection{Stage 1: Autonomous Collection and HTML Normalization}
The pipeline begins with an API-driven trigger. The system utilizes the core candidate model (e.g., GPT-OSS-20B) to generate specialized search queries based on the raw input title or CVE ID. A JavaScript-based orchestration layer then coordinates headless browser instances to fetch content from diverse sources (e.g., security blogs, GitHub advisories). Raw HTML is passed through a normalization module that strips boilerplate, navigation bars, and inaccessible URLs, converting the content into clean plain text.

\subsubsection{Stage 2: Heuristic Relevance Filtering}
To prevent ``information drowning,'' the fetched corpus undergoes a model-driven quality gate. The candidate model performs a rapid evaluation to determine if each document contains actionable threat data; only segments with specific technical indicators---exploit code, mitigation strategies, or threat actor aliases---are forwarded to the indexing stage, significantly increasing the information density of the final prompt.

\subsubsection{Stage 3: Dual-Path Hybrid RAG and Contextual Anchor}

Retrieval-Augmented Generation \citep{lewis2020rag} grounds model outputs in retrieved external evidence, reducing hallucinations for knowledge-intensive tasks. Our system extends this paradigm with a \textbf{Dual-Path Retrieval} mechanism designed to synthesize real-time \textbf{Dynamic External Intelligence} with a persistent \textbf{Internal Security Defense Profile}. This approach allows the model to perform contextual risk calibration by cross-referencing global threats against the organization's specific defensive posture.

\paragraph{Dual-Path Retrieval Architecture}
The retrieval engine bifurcates the data acquisition process into two distinct streams based on their temporal relevance and source, as compared in Table~\ref{tab:dual_path_rag}.

\begin{table}[htbp]
\centering
\caption{Dual-path hybrid RAG retrieval architecture.}
\label{tab:dual_path_rag}
\begin{tabular}{llp{2.8cm}p{7.5cm}}
\toprule
Path & Type & Persistence & Content \\
\midrule
External & Dynamic & Session-only & CVE technical details, public threat news.  (purged after analysis)\\
Internal & Static & Permanent & Organizational Security Defense Profile. \\
\bottomrule
\end{tabular}
\end{table}

\paragraph{Security Defense Profile Representation}
To provide the model with ``analyst-level'' situational awareness, the internal profile is represented as a structured metadata object as below.

\begin{responsebox}{Security Defense Profile Schema}
\begin{Verbatim}[fontsize=\small]
{
  "enterprise_defense_profile": {
    "monitored_assets": {
      "industries": ["Financial Services", "Telecommunications", "..."],
      "geographies": ["Global Operations", "..."]
    },
    "internal_capabilities": [
      {
        "function": "Patch Management",
        "description": "Enterprise-wide vulnerability remediation lifecycle."
      },
      {
        "function": "Dark Web Reconnaissance",
        "status": "Operational",
        "description": "Active tracking of threat actor forums."
      },
      {
        "function": "CVE tracked",
        "content": ["CVE-2024-XXXX", "..."]
      },
      {
        "function": "Standard",
        "content": ["ISO27001:{...}", "..."]
      }
    ],
    "external_intelligence_nodes": {
      "premium_partners": ["Mandiant (29 active syncs)", "Microsoft", "..."],
      "shared_platforms": ["Cyware Portal", "VDI Environments", "..."]
    },
    "threat_tracking_metrics": {
      "monitored_cves": ["CVE-2024-XXXX (High Priority)", "..."],
      "tracked_actors": ["Salt Typhoon", "Cl0p", "..."],
      "compliance_gates": ["GDPR", "CISA KEV", "..."]
    }
  }
}
\end{Verbatim}
\end{responsebox}

The primary advantage of this dual-path architecture is the ability to perform \textbf{Risk Calibration}. During the synthesis phase, the model reconciles conflicting data points from the two paths. The \textbf{Dynamic path} may signal that a specific CVE poses a ``High Risk'' based on active exploitation observed in public threat feeds. Simultaneously, the \textbf{Static path} may confirm that the same CVE is already ``Under Tracking'' within the organization's vulnerability management workflow. By correlating these two signals, the model determines that while the global threat level is high, the \textbf{Effective Risk} to the organization is mitigated by existing internal controls---producing targeted, localized recommendations that reflect the true operational reality of the defense team.

\subsubsection{Stage 4: Synthesis and Customized Analyst Insight}
In the final stage, the candidate model synthesizes the raw news with the hybrid context retrieved from Stage 3. Unlike standard CTI tools, the model uses retrieved environmental context to generate the Analyst Insight section, enabling it to assess whether a new CVE impacts the organization's current software dependencies or violates a specific policy. To ensure machine-readability, an output validator checks the generated JSON against a strict schema; a ``dirty tag'' filter removes LLM artifacts (e.g., Markdown code blocks), delivering a pure data object to the SOC.

\subsection{The DPO Alignment Loop}
The architecture is designed as a self-correcting closed-loop system. Unlike standard training pipelines, this loop is integrated into the n8n orchestration layer so that every inference failure serves as a diagnostic signal for model optimization.

\subsubsection{Preference Data Harvesting and Scaling}
For every raw news item processed by the pipeline, the system triggers parallel inference across all three candidate models (8B, 20B, and 70B). During the experimental phase, 2,970 raw CTI news items were processed, generating approximately 8,900 candidate responses. Every response is logged with its complete RAG metadata (retrieved technical segments and policy context) and a hardware timestamp, allowing the DPO process to reconstruct the exact reasoning environment the model faced during failure.

\subsubsection{Automated Scoring and Pair Synthesis}
The transition from raw output to a DPO preference pair (Chosen vs.\ Rejected) is governed by the three-tier automated auditor described in Table~\ref{tab:pair_labeling}.

\begin{table}[htbp]
\centering
\caption{DPO pair labeling: three-tier automated auditor.}
\label{tab:pair_labeling}
\begin{tabular}{lp{6.5cm}p{4cm}}
\toprule
Tier & Criterion & Label Outcome \\
\midrule
1 — Structural & Fails \texttt{is\_pure\_json} (Markdown artifacts, truncated braces) & Immediately \textbf{Rejected}. \\
2 — AI Judge & GPT-5.1 overall score $< 3$ (missing CVE mappings, vague analysis) & \textbf{Rejected}. \\
3 — Ground Truth & Passes all checks; sourced from high-scoring model output or {Organization} Daily Brief (fallback) & Labeled \textbf{Chosen}. \\
\bottomrule
\end{tabular}
\end{table}

\subsubsection{Computational Resource Management for DPO}
Executing DPO across a multi-scale matrix requires significant computational coordination. Preference pairs are accumulated into batches of 128--256 before triggering LoRA-based updates, reducing catastrophic forgetting. Rejected samples are archived in a PostgreSQL database, enabling replay-based verification that updated model versions no longer regress on previously difficult inputs. Weight updates are performed exclusively on a single A100 GPU, completing fine-tuning within hours rather than days.

\subsection{Hardware Infrastructure and Deployment}
\label{sec:hardware}
A critical contribution of this work is the deployment of expert-level agents on private infrastructure to ensure data sovereignty. All model training---DAPT, SFT, and DPO---was conducted on a single A100 GPU (80 GB VRAM) provisioned via the corporate Run:AI cluster. For inference and serving, models were deployed on a local workstation (Ubuntu 22.04, 128 GB RAM) equipped with dual RTX 4090 GPUs (24 GB VRAM each) via vLLM \citep{kwon2023vllm}. Llama3-8B was served on a single GPU, while GPT-OSS-20B required tensor parallelism across both GPUs (total 48 GB) to accommodate its model weights at 8,192-token context length. The end-to-end pipeline is orchestrated through n8n.

Hardware constraints directly shaped several training design decisions. Llama3-8B was trained in full BF16 (model weights $\approx$16 GB), while GPT-OSS-20B required 4-bit NF4 quantization (weights $\approx$10 GB) to remain within the 80 GB budget at a sequence length of 8,192 tokens. Both models applied LoRA (rank 64) across all attention and feed-forward layers, with gradient checkpointing and 8-bit AdamW to minimize peak VRAM usage. DPO for Primus-70B was not feasible on this hardware: at 4-bit quantization the model weights alone occupy $\approx$35 GB, and combined with LoRA adapters and activation gradients at 8,192-token sequences the total VRAM demand reliably exceeds 80 GB. Primus-70B was therefore maintained at its SFT checkpoint and serves as a high-parameter reference baseline.

\subsection{Prompt Engineering and Template Design}
To ensure consistency across the multi-scale model matrix, we developed a standardized set of prompt templates for each stage of the pipeline. These prompts are designed to minimize hallucinations and enforce technical granularity.

\subsubsection{Reasoning and Synthesis Prompts (SFT and Test)}
The SFT and Test stages share a unified template. This prompt provides the model with the Hybrid RAG context (external news plus internal environment/policy) and mandates a three-field JSON output (Why it matters, Summary, and Analyst Insight), the same fields evaluated by the AI Judge.

\begin{promptbox}{Reasoning and Synthesis Prompt (SFT / Test)}
\begin{Verbatim}[fontsize=\small]
You are a Senior CTI Analyst. Based on the provided
internal security policy [Policy] and external threat
data [Context], generate a structured analysis in JSON
format with three fields: why_it_matters, summary, and
analyst_insight.
\end{Verbatim}
\end{promptbox}

\subsubsection{Autonomous Collection Prompts}
Two prompts govern the autonomous data collection stage. The \textbf{search query generation} prompt instructs the model to decompose a raw title into optimized search terms (e.g., combining CVE IDs with specific vendor names and ``exploit'' or ``PoC'' keywords). The \textbf{relevance filtering} prompt applies binary classification:

\begin{promptbox}{Relevance Filtering Prompt}
\begin{Verbatim}[fontsize=\small]
Does the following text contain actionable technical
indicators or mitigation strategies? Answer only "Yes"
or "No" followed by a one-sentence justification.
\end{Verbatim}
\end{promptbox}

\subsubsection{AI-Judge Alignment Prompt}
\label{sec:judge_prompt}
The AI-Judge (GPT-5.1) evaluates each model output against the human-written Organization Daily Brief reference using a two-part prompt. The \textbf{system prompt} defines the evaluation role and scoring rubric:

\begin{promptbox}{AI-Judge System Prompt}
\begin{Verbatim}[fontsize=\small]
You are an expert Cyber Threat Intelligence (CTI) analyst
evaluating AI-generated CTI summaries.

You will be given:
1. A human analyst's reference CTI analysis (ground truth)
2. An AI model's generated CTI analysis

Both contain three fields: why_it_matters, summary,
and analyst_insight.

Score each field from 1 to 5 based on accuracy, factual
correctness, coverage, clarity, and relevance.

Return ONLY a JSON object in this exact format:
{
  "why_it_matters_score": <1-5>,
  "why_it_matters_reason": "<one sentence>",
  "summary_score": <1-5>,
  "summary_reason": "<one sentence>",
  "analyst_insight_score": <1-5>,
  "analyst_insight_reason": "<one sentence>",
  "overall_score": <1-5>
}
\end{Verbatim}
\end{promptbox}

The \textbf{user prompt} presents the reference and model output side by side:

\begin{promptbox}{AI-Judge User Prompt}
\begin{Verbatim}[fontsize=\small]
## Human Reference
**Why it matters:** {reference.why_it_matters}
**Summary:** {reference.summary}
**Analyst Insight:** {reference.analyst_insight}

---

## AI Output
**Why it matters:** {output.why_it_matters}
**Summary:** {output.summary}
**Analyst Insight:** {output.analyst_insight}

Score the AI output against the human reference.
\end{Verbatim}
\end{promptbox}

\section{Experiment and Evaluation}

Existing studies have validated LLM judges as scalable alternatives for reference-free quality assessment \citep{zheng2023judging, liu2023geval}, and domain-specific benchmarks confirm the need for CTI-tailored evaluation \citep{alam2024ctibench, cheng2026ctiarena}. In this study, we adopt a hybrid reference-based evaluation strategy: automated structural metrics (Context-Judge) assess syntactic compliance against the target schema, semantic similarity (SSA) measures alignment with human-written references, and GPT-5.1 qualitative scoring (LLM-Judge) evaluates analytic depth---detailed in the subsections below.

All qualitative scores are reported on a 1--5 scale. \textbf{High-Performance Rate (HPR)} is defined as the fraction of outputs with an overall score $\geq 4$. \textbf{Word Count Average (WC-Avg)} denotes the mean number of words in the generated outputs, used as a proxy for response verbosity and technical density.

\subsection{Comparative Analysis: DAPT + SFT Performance}

This subsection evaluates the cumulative impact of DAPT and SFT across structural and qualitative dimensions. We begin by describing the dataset configuration and evaluation task, followed by a systematic multi-model baseline comparison.

\subsubsection{Dataset and Task Setup}
The initial phase of evaluation focuses on the effectiveness of Domain-Adaptive Pre-training (DAPT) and Supervised Fine-Tuning (SFT) in aligning models with professional cybersecurity standards. Following the dataset split in Table~\ref{tab:dataset_split}, the SFT phase trained on 1,960 records to establish adherence to the three-field CTI output format, while the held-out test set of 1,010 records ($N = 1{,}010$) was used for evaluation throughout this section.

\subsubsection{Baseline Comparison}
This stage involves a multi-dimensional evaluation using the 1,010 test dataset records to compare the post-DAPT-SFT domain specialists against the GPT-5.4 frontier reference.
We executed Domain-Adaptive Pre-training (DAPT) and Supervised Fine-Tuning (SFT) on our core targets, evaluating them across the same test horizon.

\begin{table}[htbp]
\centering
\caption{Post-DAPT-SFT: Automated Metrics (Context-Judge, $N = 1{,}010$)}
\label{tab:post_sft_context_judge}
\begin{tabular*}{\linewidth}{@{\extracolsep{\fill}}lccc}
\toprule
Model & PJR & SSA & WC-Avg \\
\midrule
Llama3-8B & 0.0\% & 0.843 & 140 \\
GPT-OSS-20B & 99.4\% & 0.862 & 298 \\
Primus-70B (SFT only) & 6.8\% & 0.859 & 463 \\
GPT-5.4 (Frontier Ref) & \textbf{100.0\%} & \textbf{0.870} & 373 \\
\bottomrule
\end{tabular*}
\end{table}

\begin{table}[htbp]
\centering
\caption{Post-DAPT-SFT: Qualitative Scoring (LLM-as-Judge, $N = 1{,}010$)}
\label{tab:post_sft_llm_judge}
\begin{tabular*}{\linewidth}{@{\extracolsep{\fill}}lccccc}
\toprule
Model & Overall & WIM & Summary & ANI & HPR\\
\midrule
Llama3-8B & 3.550 & 3.667 & 3.743 & 3.017 & 58.2\% \\
GPT-OSS-20B & 4.403 & 4.452 & 4.473 & 4.282 & 96.2\% \\
Primus-70B (SFT only) & 4.101 & 4.302 & 4.136 & 4.043 & 97.0\% \\
GPT-5.4 (Frontier Ref) & \textbf{4.523} & \textbf{4.818} & \textbf{4.737} & \textbf{4.436} & \textbf{98.4\%} \\
\bottomrule
\end{tabular*}
\end{table}

The initial baseline results confirm that commercial frontier configurations like GPT-5.4 are exceptionally powerful out-of-the-box. The findings are as follows:

\begin{itemize}
    \item \textbf{Structural Perfection vs.\ Fragmentation}: GPT-5.4 achieved a perfect 100\% Pure JSON Rate with zero dirty tags, setting the gold standard for structural compliance. Among the private models, the post-SFT training yielded a massive structural remediation for GPT-OSS-20B, rocketing its PJR to 99.4\%. However, Llama3-8B collapsed to a 0.0\% raw PJR due to systemic closing-brace omissions under tight token constraints, while Primus-70B (SFT) continued to struggle with Markdown artifacts despite its high intelligence.
    \item \textbf{Semantic Convergence}: Interestingly, all models (including GPT-5.4) clustered around a semantic similarity (SSA) of 0.84--0.87. This suggests that the DAPT/SFT process successfully aligned our private models' core content relevance with state-of-the-art proprietary models.
    \item \textbf{Output Stability}: GPT-5.4 exhibited the highest stability, indicating a highly controlled generation process compared to the higher narrative variance and verbosity seen in Primus-70B (SFT).
\end{itemize}

\paragraph{AI-Judge Quality Analysis}
We employed GPT-5.1 as an automated AI-judge to perform qualitative scoring on a scale of 1 to 5 across the critical structural boundaries of the threat briefing schema. At the mid-scale, the introduction of DAPT-SFT completely transformed GPT-OSS-20B: its Analyst Insight score reached 4.282 and its High-Performance Rate expanded to 96.2\%, aggressively approaching the 98.4\% baseline of GPT-5.4. In contrast, the 8B architecture exhibited a capability paradox; while the post-DAPT-SFT Llama3-8B achieved a qualitative Overall Mean of 3.550 and HPR of 58.2\% demonstrating reasonable content quality, this was accompanied by a total structural collapse in which PJR dropped to 0.0\% due to systemic closing-brace omissions under tight token constraints---revealing that for small models, domain specialization can raise content quality while simultaneously causing format compliance to break down. This divergence points to a broader parameter dependency in structural adherence; while large or natively structured models can balance depth and format, small parameter architectures sacrifice formatting priority when forced to maximize domain-dense reasoning, and this structural bottleneck directly justifies the necessity of the DPO correction stage to inject explicit professional behavioral constraints.

While GPT-5.4 leads on overall scores, \textbf{specialized private models gain a distinct contextual advantage in Analyst Insights} by incorporating organization-specific knowledge such as internal vulnerability tracking, patch status, and compliance posture that generic frontier APIs cannot access without exposing sensitive internal data. This organizational grounding motivates the subsequent DPO alignment phase to further refine the 20B/70B models into specialized expert agents.

\subsection{Expert Optimization: Impact of DPO Alignment}

Building on the DAPT-SFT baselines established above, this subsection details the DPO alignment phase and its effect on model behavior at the 8B and 20B scales. We first describe the preference dataset construction strategy, then examine training dynamics and final performance evolution.

\subsubsection{DPO Dataset Generation and Strategic Partitioning}

\paragraph{Scope and Computational Constraints}
In this phase, we focused on the alignment of \textbf{Llama3-8B} and \textbf{GPT-OSS-20B}. Due to the substantial VRAM requirements for performing DPO on 70-billion-parameter architectures---which necessitate simultaneous loading of both policy and reference models---the \textbf{Primus-70B} model was maintained at its SFT checkpoint. On the $N = 1{,}010$ test set, Primus-70B (SFT only) reached an \textit{Analyst Insight} score of 4.043 and the highest HPR among the private models (97.0\%; Table~\ref{tab:post_sft_llm_judge}). It therefore serves as a high-parameter reference point from that evaluation; it is not part of the $N = 150$ comparison below.

\paragraph{Dataset Construction and Multi-Model Filtering}
We utilized a multi-stage pipeline to generate preference pairs. The \textit{Rejected} response is the original SFT output that triggered quality or structural failures, while the \textit{Chosen} response is the model output when it passes all automated verification checks; if no high-quality output is available, the structured Organization Daily Brief entry serves as the fallback.

Two primary DPO datasets were generated, as summarized in Table~\ref{tab:dpo_sets}.

\begin{table}[htbp]
\centering
\caption{DPO alignment datasets (150 hard-sample records held out for evaluation).}
\label{tab:dpo_sets}
\begin{tabular}{lp{8.5cm}c}
\toprule
Model & Alignment Focus & Triggered Records \\
\midrule
Llama3-8B & Low Analyst Insight scores and output truncation & 691 \\
GPT-OSS-20B & Structural integrity; non-standard JSON keys & 440 \\
\bottomrule
\end{tabular}
\end{table}

\paragraph{The Final Evaluation Set (Overlap Sampling)}
To ensure a rigorous and fair comparison, we identified the 291 records that appeared in the initial DPO candidate pools of all three models (Llama3-8B, GPT-OSS-20B, and Primus-70B), i.e., records on which every model's initial output failed the structural or quality criteria. From this overlap, we randomly sampled 150 records (fixed seed) to form the Final Evaluation Dataset. Because selection was based on the models' initial outputs, this set is hard relative to the starting models rather than to the DAPT-SFT checkpoints, which is why the adapted 20B model already scores highly on it. To prevent data leakage, these 150 records were strictly excluded from all DPO training data. Tables~\ref{tab:dpo_context} and~\ref{tab:dpo_llm} report results on this set.

\begin{table}[htbp]
\centering
\caption{DPO Evolution: Automated Metrics (Context-Judge, $N = 150$)}
\label{tab:dpo_context}
\begin{tabular*}{\linewidth}{@{\extracolsep{\fill}}lcccc}
\toprule
Model & PJR & SSA & WC-Avg & $N_{ai}$ \\
\midrule
Llama3-8B DAPT-SFT & 0.000 & 0.842 & 140 & 150 \\
Llama3-8B DPO & 0.000 & 0.840 & 138 & 150 \\
\midrule
GPT-OSS-20B DAPT-SFT & 0.994 & 0.862 & 298 & 150 \\
\textbf{GPT-OSS-20B DPO $\star$} & 0.994 & 0.863 & 311 & 150 \\
\midrule
GPT-5.4 (Frontier Ref) & \textbf{1.000} & \textbf{0.870} & \textbf{374} & 150 \\
\bottomrule
\end{tabular*}
\end{table}

\begin{table}[htbp]
\centering
\caption{DPO Evolution: Qualitative Scoring (LLM-as-Judge, $N = 150$). GPT-5.4 refused 4 of the 150 requests (over-rejection); these are scored as 1, so a blocked analysis counts as a failed one.}
\label{tab:dpo_llm}
\begin{tabular*}{\linewidth}{@{\extracolsep{\fill}}lccccc}
\toprule
Model & Overall & WIM & Summary & ANI & HPR \\
\midrule
Llama3-8B DAPT-SFT & 3.267 & 3.336 & 3.541 & 2.788 & 32.2\% \\
Llama3-8B DPO & 3.027 & 3.322 & 3.144 & 2.692 & 17.8\% \\
\midrule
GPT-OSS-20B DAPT-SFT & 4.383 & 4.456 & 4.456 & 4.161 & 97.3\% \\
\textbf{GPT-OSS-20B DPO $\star$} & 4.430 & 4.463 & 4.497 & 4.174 & \textbf{98.0\%} \\
\midrule
GPT-5.4 (Frontier Ref) & \textbf{4.620} & \textbf{4.667} & \textbf{4.533} & \textbf{4.540} & 97.3\% \\
\bottomrule
\end{tabular*}
\end{table}

\paragraph{Analyst Insight Alignment}
The preference alignment results over the hard evaluation subset expose critical findings. For small architectures, the alignment process introduces a regressive pattern; forcing negative preference constraints on Llama3-8B at step 10 further degraded its performance, dropping its overall qualitative score to 3.027 and cutting its High-Performance Rate nearly in half to 17.8\%. This is consistent with an alignment tax linked to limited parametric capacity, although a single 8B model cannot establish the cause.

Conversely, preference optimization on the mid-scale architecture hit a crucial localized optimum at step 20 (DPO-20). The model successfully maintained its pristine structural fidelity (99.4\% PJR) while pushing its technical density forward (word count expanding to 311). Most notably, its critical scores rose cleanly across all fields, driving its operational readiness index to an elite 98.0\% High-Performance Rate on the most demanding tasks.

\subsubsection{Performance Evolution After DPO}

\paragraph{Analysis of Model Divergence}
The results on the hard-sample evaluation set reveal several critical insights regarding model scale and preference alignment. Specifically, regarding the performance of the 20B model, GPT-OSS-20B exhibited the most successful adaptation; post-DPO, its scores on the hard set improved on every field, with Analyst Insight rising from 4.161 to \textbf{4.174}. By training on specialized preference pairs, this 20B model transitioned from generic synthesis to context-aware intelligence, justifying its role as a high-efficiency specialist. Furthermore, when evaluating structural remediation versus scale, a primary metric for SOC readiness is the Pure JSON Rate. While Primus-70B (SFT) remained hindered by ``Dirty Tags'' (6.8\% PJR on the $N = 1{,}010$ test set; Table~\ref{tab:post_sft_context_judge}), the DPO-tuned 20B model attained \textbf{99.4\%} native reliability, confirming that DPO combined with targeted SFT is a more effective mechanism for enforcing strict machine-readable constraints than raw parameter scaling alone. However, an alignment tax was observed on the smaller-scale model; Llama3-8B demonstrated this trade-off because, despite a slight gain in Analyst Insight during the initial SFT phase, the introduction of contrastive preference gradients caused overall quality to decline, suggesting that for this 8B model the simultaneous pressure of maintaining structural integrity and high-density reasoning exceeds its parametric capacity. Finally, this underscores a localized context advantage; while GPT-5.4 maintains superior general reasoning, the 20B model's proximity to its scores in technical reasoning highlights the strategic value of private alignment. By integrating the Organization Security Defense Profile through DPO, we created an agent capable of providing localized actionable depth that rivals much larger proprietary models.

\section{Conclusion}

This paper presented a multi-scale, privacy-preserving framework for Cyber Threat Intelligence synthesis, combining Domain-Adaptive Pretraining, Supervised Fine-Tuning, and Direct Preference Optimization across three model scales: 8B (Llama3), 20B (GPT-OSS), and 70B (Primus). Our experiments yield several key findings.

First, domain adaptation via DAPT-SFT consistently improves content quality: GPT-OSS-20B achieved a High-Performance Rate of 96.2\% and an overall qualitative score of 4.403, closely approaching the GPT-5.4 frontier ceiling (4.523). Second, model scale interacts non-trivially with task demands. Small models (8B) suffer a structural bottleneck under dense domain reasoning---a ``capability paradox'' where improved content quality coincides with total format collapse (PJR to 0.0\%). Third, DPO alignment resolves this tension at the 20B scale: on the $N = 150$ hard set, GPT-OSS-20B DPO-20 achieves 98.0\% HPR while maintaining 99.4\% PJR, compared with 97.3\% HPR for GPT-5.4 on the same records (including four over-rejected requests), although GPT-5.4 retains a higher mean quality score (4.620 vs.\ 4.430). This shows that a DPO-aligned mid-sized private model (20B) can approach frontier-level quality without compromising data sovereignty. Fourth, for the 8B architecture, an ``Alignment Tax'' was observed: contrastive preference gradients degraded overall quality across all DPO checkpoints, suggesting that, at least for this 8B model, parametric capacity was insufficient to absorb preference optimization without regression.

The localized context advantage of private models is a key contribution. By integrating the organizational Security Defense Profile through the DPO alignment loop, the 20B specialist generates analyst insights referencing internal vulnerability tracking, patch status, and compliance obligations---a capability that generic frontier APIs cannot replicate without exposing sensitive internal data.

\paragraph{Limitations.}
Several limitations warrant acknowledgment. First, the same LLM judge (GPT-5.1) was used both to label DPO preference pairs and to score the final evaluation, so the aligned models are optimized toward the judge that evaluates them; part of the measured gain may reflect agreement with this judge's preferences rather than an independent improvement in CTI quality. GPT-OSS-20B and the GPT-5.4 reference also come from the same provider as the judge, which may favor their style. Ruling this out requires an independent judge from a different model family and human analyst ratings on a subset. Because the judge is an external API, the evaluation protocol itself is not privacy-preserving; the privacy claims of this work apply to the deployed model, not to how it was evaluated. Second, we do not report zero-shot or prompted baselines for the untrained open-weight models, nor an ablation isolating DAPT, SFT, and DPO, so it remains open whether DAPT and SFT alone account for most of the gain. Third, the DPO improvements for GPT-OSS-20B are small (overall score 4.383 to 4.430 on $N = 150$), and we report no confidence intervals or significance tests. At this sample size, the HPR difference between GPT-OSS-20B DPO (98.0\%) and GPT-5.4 (97.3\%) corresponds to a single record and should be read as parity rather than an advantage. Fourth, the two DPO-trained models were trained under different conditions---Llama3-8B in full BF16 and GPT-OSS-20B in 4-bit NF4---so scale, architecture, and numerical precision are confounded; the alignment tax observed for Llama3-8B rests on a single model and should not be generalized to all sub-10B models. Fifth, the Chosen responses were drawn from a priority cascade (high-scoring model output primary, Organization Daily Brief as fallback), which may introduce stylistic bias toward the dominant source in the preference signal. Finally, the evaluation set covers only English-language CTI articles, and the 70B model (Primus) was excluded from DPO due to VRAM constraints, leaving its alignment potential unmeasured.

\paragraph{Future Work.}
Future directions include: (1) applying DPO at the 70B scale using distributed LoRA strategies \citep{hu2022lora}; (2) extending the dual-path RAG architecture \citep{lewis2020rag} with real-time CVE feed integration and MITRE ATT\&CK \citep{strom2018attack} enrichment; (3) exploring iterative or online preference learning to continuously refine the preference signal quality; (4) conducting a formal ablation study isolating the individual contributions of DAPT, SFT, and DPO to overall performance gains; and (5) incorporating domain expert feedback as an additional preference signal to further align model outputs with operational CTI analyst standards.

\bibliographystyle{plainnat}
\bibliography{references}

\end{document}